\documentclass[sigconf,nonacm]{acmart}
\setcopyright{none}
\usepackage{balance} 
\usepackage{algorithm}
\usepackage{algpseudocode}
\usepackage{float}
\usepackage{xfrac}
\usepackage{tikz}
\usepackage[textsize=scriptsize,textwidth=1cm]{todonotes}
\usepackage{xurl}
\usetikzlibrary{arrows.meta}
\usepackage{booktabs}
\usepackage{tabularx}

\title[Creating Synthetic Event Logs With Business Process Simulations]{Creating Synthetic Event Logs With Business Process Simulations}

\author{Nicholas Saloufakos}
\affiliation{
  \institution{Queen's University}
  \city{Kingston}
  \country{Canada}}
\email{nicholas.saloufakos@queensu.ca}

\author{Karla Giacinti Mora }
\affiliation{
  \institution{The Bank of Nova Scotia}
  \city{Toronto}
  \country{Canada}}
\email{karla.giacintimora@scotiabank.com}

\author{Christian Muise}
\affiliation{
  \institution{Queen's University}
  \city{Kingston}
  \country{Canada}}
\email{christian.muise@queensu.ca}

\author{Connor Little}
\affiliation{
  \institution{Queen's University}
  \city{Kingston}
  \country{Canada}}
\email{connor.little@queensu.ca}

\begin{abstract}
Event logs from business processes within financial institutions can be hard to obtain and often contain sensitive customer personal and financial data. These issues limit their availability for analysis and process mining. Given this, we need to explore alternative techniques that enable process mining when access to authentic data is limited. We present a configurable discrete-event business process simulation that generates synthetic event logs for a customer service system of a major top-five Canadian financial institution. The goal of this simulation is to create event logs that preserve important structural and behavioural patterns found in the original data without containing any authentic customer information so that process mining may then be explored. Samples of authentic event logs are used to inform the design of this simulation and the types of incidents it can create. Users can also modify the simulation's behaviour through its many parameters that control probabilistic employee behaviour and simulation length. This configuration allows users to investigate how proposed changes to the real-world system may affect simulated activity paths, completion times, and incident outcomes. We evaluate our approach by comparing the case variants, activity paths, and outcome distributions between the authentic and synthetic event logs to assess how effective the generated logs are for extracting useful insights from the original process.
\end{abstract}


\newcommand{\BibTeX}{\rm B\kern-.05em{\sc i\kern-.025em b}\kern-.08em\TeX}

\newcommand{\paramname}[1]{%
  {\urlstyle{tt}\nolinkurl{#1}}%
}

\newcommand{\paramtarget}[2]{%
  \hypertarget{param:#1}{\paramname{#2}}%
}

\newcommand{\paramref}[2]{%
  \hyperlink{param:#1}{\paramname{#2}}%
}

\begin{document}




\maketitle 
\renewcommand{\shortauthors}{Saloufakos et al.}


\section{Introduction}

Process mining is a powerful analytical method that uses event log data to examine how processes are executed and extract insights for optimization~\cite {Aalst16}. One application of process mining is optimizing systems in banks and other financial institutions~\cite{DeWeerdt13, Aydemir9}. However, in domains such as finance, data often comes with strict security and privacy requirements~\cite{Assefa20}. These requirements make process mining difficult for research purposes, as access to and availability of the required data are therefore limited. As such, alternative sources of event logs must be considered.

We propose and implement business process simulation to create synthetic event logs based on, and informed by, a small sample of authentic event logs for process mining. This synthetic data approach has many advantages. The simulation length can be scaled as needed to create any amount of data, and potential improvements or optimizations to the business process can be tested by altering simulation parameters. Additionally, this synthetic data contains no authentic customer personal or financial data. Thus, it allows the data to be accessed in the quantities required and without privacy-related restrictions, which ultimately allows for more streamlined and efficient process mining. 

To implement this approach, we created a configurable discrete-event simulation (DES) to produce synthetic event logs of a financial institution's customer support system. DES is a simulation method that models a system as a sequence of discrete state changes through time~\cite{Banks99}. Our simulation models individual employees' actions probabilistically through a comprehensive set of parameters. Employees are modelled as independent processes that create, work on, and resolve incidents through repeated work sessions. We record their interactions with the system as structured event logs and then export them to create synthetic data. Users can modify these parameters to fine-tune the model's behaviour and explore alternative business-process settings.

We evaluate the simulation through comparison with authentic event logs and validate it with review by subject matter experts from our industry partner. Variant and path analysis compares the synthetic logs with the authentic logs to assess their similarity in terms of activity sequences, variant distributions, and incident outcomes. The simulation succeeds in reproducing common process activities, access control behaviour, and favourable outcome proportions; this demonstrates the simulation's ability to reproduce important structural and behavioural patterns.



\section{Background}\label{sec:background}

\subsection{Process Mining and Event Logs}
Process mining encompasses \textbf{process discovery}, which derives a process model by identifying the underlying patterns of how a process actually unfolds; \textbf{conformance checking}, which detects deviations of the recorded process structure from an intended process model; and \textbf{process enhancement}, which is used to improve an existing process model~\cite{Aalst16}. It can be performed on a variety of data formats, but is most commonly done in a case-centric manner on a dataset of event logs. Event logs are a structured way of representing the temporally ordered sequence of events that a single instance of a business process, also known as a case, underwent. An event represents a single action and is stored as its own row in the larger dataset. For case-centric process mining, this row must contain: a case ID that uniquely identifies each case, a semantically meaningful activity name, and the timestamp of the individual action~\cite{Aalst10}. Further columns are often also included to capture more of the context around each action. One case is a collection of many individual events; see Table~\ref{tab:data_example} for an example of event logs. 

\subsection{The Customer Support System}

Our work focuses on creating synthetic event logs for a regional customer support portal for a major top-five Canadian financial institution, used by employees to handle customer requests, claims, and complaints across an entire geographic region. For the purposes of security and privacy, several details of this system have been redacted or slightly altered. In the customer support system, a case is called an incident, which represents a specific request, claim, or complaint. Employees create an incident in the system when a customer contacts the institution by email, phone, social media, website, or in person at a branch. The actions taken by employees to investigate and resolve an incident are then logged as events.

When an incident is opened, several attributes describing both the customer and the incident are recorded; these include customer information such as name, address, email, phone number, etc, and incident information such as incident type, incident category, subcategory, and description. Two of the most important attributes set at incident creation are the service level agreement (the SLA) and the ``potential risks'' flag. The service level agreement represents the required time, in days, for that particular incident to be resolved, and the potential risks flag marks whether an employee believes certain potential risk factors are present in the incident. These attributes have large downstream effects on how the incident is handled.

Throughout an incident's life cycle, the three most important actions are ``clarifications'', ``field edits'', and ``access controls''. Clarifications represent the employee reaching out to the customer to request further information. Field edits represent employees updating some attribute, such as changing the customer's address or changing a false potential risk flag to true. Lastly, access controls represent an employee otherwise interacting with the incident within the internal computer system. Access controls are often a by-product of other actions and hold little semantic meaning on their own.

An incident can be concluded in three ways: \textbf{closed}, \textbf{cancelled}, or \textbf{reassigned}. An incident is cancelled when it is determined to lack the merit to remain open, and reassigned when it is determined that it has been assigned to an incorrect transit. A transit is the branch or department to which the incident is assigned for handling. Closing an incident is the "standard" way to end it and happens most frequently. When closing an incident three important attributes are logged, these being response type, customer satisfaction, and root cause. The response type represents whether the employee deems that the final outcome was ``favourable'' or ``non-favourable'' to the customer; customer satisfaction is closely related and represents whether the customer marked themselves as satisfied with the outcome of the incident; and root cause represents what the investigation determined the cause of the customer's problem to be. A simplified example of authentic event logs from the customer support system is presented in Table~\ref{tab:data_example}.

\begin{table}[ht]
    \centering
    \caption{Sampled Simplified Event Logs}
    \label{tab:data_example}
    \begin{tabular}{l c c}\toprule
        \textit{Activity} & \textit{Case ID} & \textit{Timestamp} \\ \midrule
        PENDING & 0 & 2026-06-11 08:42:12 \\
        INCIDENT TYPE Requests & 0 & 2026-06-11 08:42:13 \\ 
        VIA Contact Center Email & 0 & 2026-06-11 08:42:13 \\
        ACCESS CONTROL & 0 & 2026-06-11 12:13:11 \\
        CLARIFICATION Missing Info & 0 & 2026-06-11 13:10:36 \\
        ACCESS CONTROL & 0 & 2026-06-11 14:06:54 \\
        ACCESS CONTROL & 0 & 2026-06-12 10:40:01 \\
        RESPONSE TYPE Favorable & 0 & 2026-06-12 11:54:28 \\
        CLOSED & 0 & 2026-06-12 12:27:32 \\ 
        PENDING & 1 & 2026-06-13 09:16:43 \\
        INCIDENT TYPE Requests & 1 & 2026-06-13 09:16:44 \\ 
        VIA Contact Center Email & 1 & 2026-06-13 09:16:44 \\
        ACCESS CONTROL & 1 & 2026-06-13 14:26:37 \\\bottomrule
    \end{tabular}
\end{table}

The accessible authentic event log data contained several thousand cases. This sample was large enough to inform the initial simulation design. In particular, it allowed us to identify the general structure of the cases, the type of actions that occur, the temporal progression of an average incident, the general occurrence rates of different incident types and subtypes, and the probabilities of certain actions and outcomes.


\section{A Parameterized Discrete-Event Simulation for Generating Synthetic Event Logs}\label{sec:simulation}

We created a probabilistic, parameterized, process-based discrete-event simulation using the Python package \textit{SimPy}~\cite{simpy26}. The simulation represents the customer support system through two entities, employees and incidents, that interact within the simulation environment. Employees are implemented as independent SimPy processes that repeatedly open, select, and work on incidents, while incidents are passive stateful objects that store their own attributes, assigned employee, work session history, and clarification history. All employee actions are restricted to Monday to Friday between the business hours set by \paramref{work-day-start}{work_day_start} and \paramref{work-day-end}{work_day_end}; this preserves realistic timestamps and calendar days, allowing proper temporal analysis later with the aforementioned process mining. This is achieved through the custom \texttt{business\_hours\_timeout()} function, which pauses all actions and employee breaks when one work day ends until the next begins. For example, an employee entering a two-hour break with only one hour left in the work day will time out for one hour, enter a separate timeout until the next work day begins, and then time out again for another hour to complete their original two-hour break.

During the simulation, every action is recorded as an event log that preserves the identity of the employee who performed it. Each of these logs contains the three vital attributes (activity name, case ID, and timestamp) required for case centric process mining in addition to several other pieces of context such as incident type, category, subcategory, and description. At the conclusion of each run of the simulation, these records are then exported to a CSV file to create our synthetic event logs.

\subsection{Configuration}
The simulation is highly parameterized and customizable, with many aspects exposed to the user through parameters. Users can set default parameters by editing a simple YAML file or apply one-time overrides for specific parameters through an interactive dashboard or the command line. The user is also able to edit the list of possible unique combinations of incident type, category, subcategory, description, and SLA (also known as the incident variants) that can be created by the simulation.

The parameters are organized into two general categories. The setup parameters shown in Table~\ref{tab:setup_parameters} control key starting settings such as temporal behaviour, while the probability parameters in Table~\ref{tab:prob_parameters} control the weights and probabilities of certain outcomes and events. Where possible, parameter values were chosen directly from our industry partner's customer support system. For parameters we could not choose directly, we calibrated them through a series of fine-tuning steps to reproduce frequencies and patterns in the authentic data, such as incident frequencies, activity occurrence rates, case durations, and outcome occurrence rates.

To introduce realistic variability across simulation runs and among individual employees, we apply Gaussian noise proportional to the magnitude to every parameter. Firstly, at the initialization of each simulation run, the probability parameters receive:
\begin{eqnarray}\label{eq:paramnoise}
x' = x + \varepsilon \text{, redrawn until } x' \geq 0
\end{eqnarray}
Where $x$ is the starting value of the parameter, $\varepsilon \sim \mathcal{N}(\mu = 0, \sigma = n|x|)$, and $n$ = \paramref{param-noise}{parameter_noise}. This creates new global-level values for each parameter that are shared by all employees and incidents. Secondly, at the creation of the employee, each one receives their own unique version of the \paramref{employee-timeout-max}{employee_timeout}, \paramref{employee-worksess-max}{employee_work_session}, \paramref{employee-work-break-max}{employee_work_break}, and \paramref{clarification-wait-max}{customer_clarification_wait} parameters with:
\begin{eqnarray}\label{eq:employeenoise}
x_i' = x + \varepsilon \text{, redrawn until } x_i' \geq 0
\end{eqnarray}
Where $i$ is the employee, $x$ is the starting value of the parameter, $\varepsilon \sim \mathcal{N}(\mu = 0, \sigma = 2n|x|)$, and $n$ = \paramref{param-noise}{parameter_noise}. The coefficient of $2$ was chosen through manual calibration to match the authentic data. The minimum and maximum pairs of applicable parameters are drawn independently, and as such the ranges between these value pairs are not guaranteed to be preserved. In both equations we independently re-draw the new parameter on negative values, this causes the actual distributions of $x'$ and $x_i'$ to become a truncated Gaussian with a right skew.

\begin{table*}[ht]
    \centering
    \caption{Simulation Set Up Parameters}
    \label{tab:setup_parameters}
    \setlength{\tabcolsep}{4pt}
    \renewcommand{\arraystretch}{0.95}
    \setlength{\aboverulesep}{1pt}
    \setlength{\belowrulesep}{1pt}
    \begin{tabular}{@{}ll@{}}
        \toprule
        \textit{Parameter} & \textit{Meaning} \\ \midrule
        \paramtarget{sim-length}{simulation_length} & Amount of days that will be simulated \\
        \paramtarget{employee-count}{employee_count} & Amount of employees that will be simulated \\
        \paramtarget{work-day-start}{work_day_start} & Start time of employee work \\
        \paramtarget{work-day-end}{work_day_end} & End time of employee work \\
        \paramtarget{employee-timeout-min}{employee_timeout_min} & Minimum length of time before an employee selects or creates an incident \\
        \paramtarget{employee-timeout-max}{employee_timeout_max} & Maximum length of time before an employee selects or creates an incident \\
        \paramtarget{employee-worksess-min}{employee_work_session_min} & Minimum length of uninterrupted work an employee will perform \\
        \paramtarget{employee-worksess-max}{employee_work_session_max} & Maximum length of uninterrupted work an employee will perform \\
        \paramtarget{employee-work-break-max}{employee_work_break_max} & Maximum interruption between consecutive work sessions on the same incident \\
        \paramtarget{clarification-wait-min}{customer_clarification_wait_min} & Minimum length of time needed for a customer to provide clarification \\
        \paramtarget{clarification-wait-max}{customer_clarification_wait_max} & Maximum length of time needed for a customer to provide clarification \\
        \paramtarget{param-noise}{parameter_noise} & Random Gaussian noise applied to select simulation parameters \\ \bottomrule
    \end{tabular}
\end{table*}

\begin{table*}[ht]
    \centering
    \caption{Simulation Probability Parameters}
    \label{tab:prob_parameters}
    \setlength{\tabcolsep}{4pt}
    \renewcommand{\arraystretch}{0.95}
    \setlength{\aboverulesep}{1pt}
    \setlength{\belowrulesep}{1pt}
    \begin{tabularx}{\textwidth}{@{}l X@{}}
        \toprule
        \textit{Parameter} & \textit{Meaning} \\ \midrule
        \paramtarget{select-unassigned-incident-chance}{select_unassigned_incident_chance} & Probability that an employee selects an incident from the unassigned queue \\
        \paramtarget{select-new-incident-chance}{select_new_incident_chance} & Probability that an employee immediately begins work on a newly created incident \\
        \paramtarget{incident-high-priority-threshold}{incident_high_priority_threshold} & Percentage left in an incident's SLA needed for it be marked as High Priority \\
        \paramtarget{hand-over-chance}{hand_over_chance} & Maximum probability that an employee places an incident in the unassigned queue \\
        \paramtarget{base-clarification-chance}{base_clarification_chance} & Base probability after a work session that an employee requests clarification \\
        \paramtarget{incident-resolution-sessions-weight}{incident_resolution_sessions_weight} & Increase in the probability of incident resolution contributed by each completed work session \\
        \paramtarget{incorrect-field-chance}{incorrect_field_chance} & Base probability that a supported incident field is generated with an incorrect or missing value \\
        \paramtarget{fraud-clarify-multiplier}{fraud_clarify_multiplier} & Factor by which the clarification probability is multiplied when an incident is potential fraud \\
        \paramtarget{clarification-retry-chance}{clarification_retry_chance} & Base probability of another clarification while correcting an incorrect or missing field \\
        \paramtarget{clarification-retry-decay}{clarification_retry_decay} & Multiplicative reduction to the clarification retry probability after each unsuccessful attempt \\
        \paramtarget{base-reassign-chance}{base_reassign_chance} & Base probability after each work session that an unresolved incident is reassigned \\
        \paramtarget{base-cancel-chance}{base_cancel_chance} & Base probability after each work session that a completed incident is cancelled \\
        \paramtarget{incident-blowup-chance}{incident_blowup_chance} & Probability after a work session that an incident experiences a burst of access-control events \\
        \paramtarget{session-factor-decay}{session_factor_decay} & Exponential decay applied to the response score for each work session \\
        \paramtarget{clarification-factor-decay}{clarification_factor_decay} & Exponential decay applied to the response score for each clarification \\ \bottomrule
    \end{tabularx}
\end{table*}

\subsection{Employees}\label{sec:employees}
\begin{figure}[ht]
\centering
\begin{tikzpicture}[
    scale=1,
    transform shape,
    line width=0.6pt,
    >={Latex[length=1.5mm, width=1.8mm]}
]
\small

\coordinate (start) at (0,1.5) {};
\node[draw, circle, align=center, minimum size=1.55cm](available) at (0,0) {Idle};
\node[draw, circle, align=center, minimum size=1.55cm](select) at (-2.3,-2) {Select\\Incident};
\node[draw, circle, align=center, minimum size=1.55cm](create) at (2.3,-2) {Create\\Incident};
\node[draw, circle, align=center, minimum size=1.55cm](clarify) at (-2.3,-4) {Clarification};
\node[draw, circle, align=center, minimum size=1.55cm](work) at (0,-4) {Work\\Session};
\node[draw, circle, align=center, minimum size=1.55cm](break) at (2.3,-4) {Work\\Break};
\node[draw, circle, align=center, minimum size=1.55cm](conclude) at (-2.3,-6) {Conclude\\Incident};
\node[draw, circle, align=center, minimum size=1.55cm](handoff) at (2.3,-6) {Handoff\\Incident};
\coordinate (return) at (-3.75,-7.25);

\draw[->] (start) -- (available.north);
\draw[->] (available) edge[loop right, looseness=4] (available);
\draw[->] (available) -- node[above left, align=center] {$P_{\text{pick}}$} (select);
\draw[<->] (available.south east) -- node[above right] {$P_{\text{create}}$} (create.north west);
\draw[->] (select.south east) -- (work.north west);
\draw[->] (create.south west) -- (work.north east);
\draw[<->] (clarify.east) -- node[above, align=center] {Eq.~\ref{eq:clarifyprob}} (work.west);
\draw[<->] (work.east) -- node[above] {Eq.~\ref{eq:workbreaklen}} (break.west);
\draw[->] (break.south) -- node[right] {Eq.~\ref{eq:handoffprob}} (handoff.north);
\draw[->] (work.south west) -- node[below right, align=center] {Eq.~\ref{eq:resolveprob}} (conclude.north east);
\draw (handoff.south) |- (return);
\draw (conclude.south) |- (return);
\draw[->] (return) |- (available.west);

\end{tikzpicture}
\caption{Simplified state-transition diagram of an Employee}
\Description{}
\label{fig:employee-flow}
\end{figure}
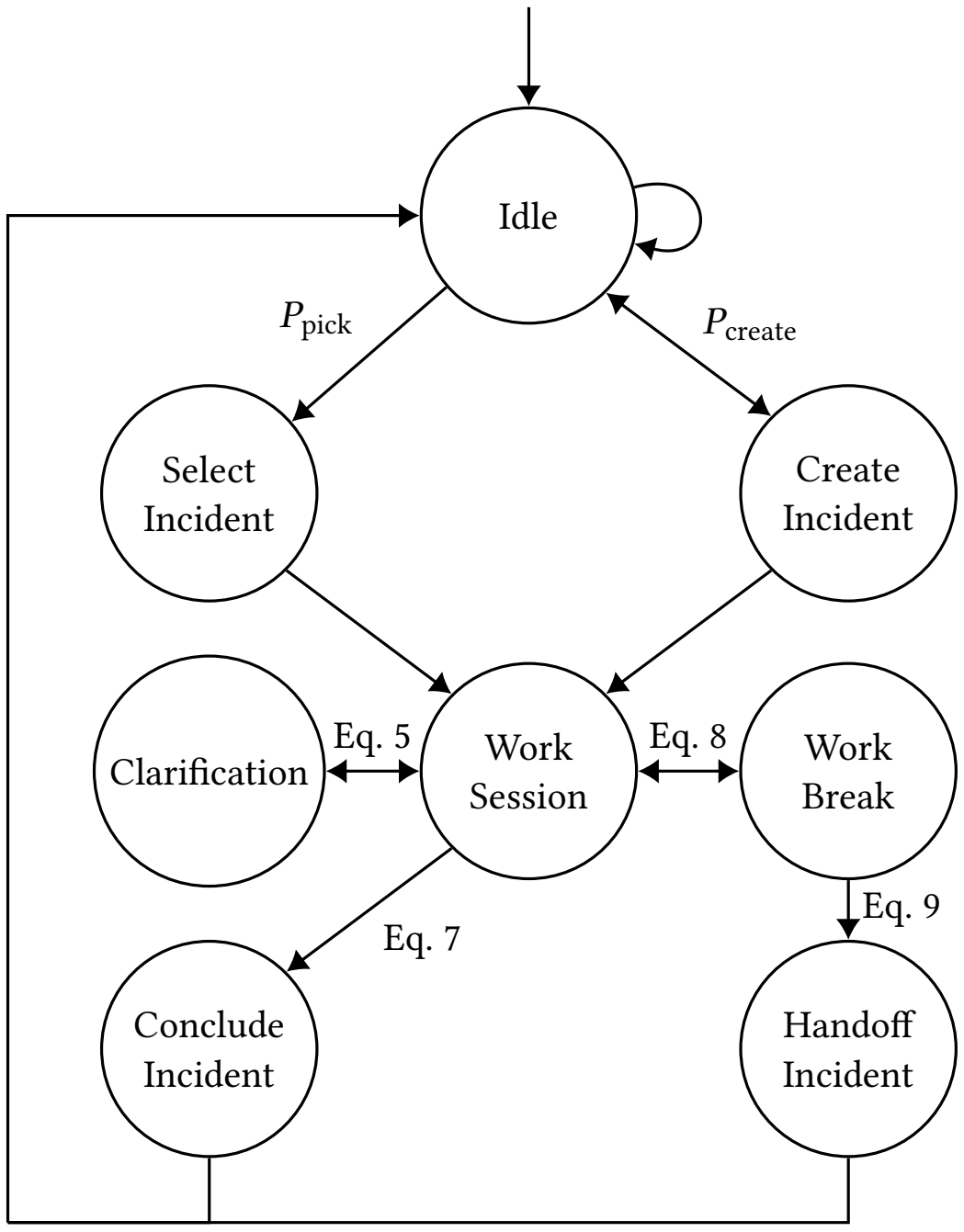

Employees operate in a loop, referred to as the ``run loop'', that runs continuously until the simulation finishes. At the beginning of each run loop, every employee enters a timeout given by a uniform distribution, the length of which (in hours) is defined by $T_{\text{timeout}} \sim \mathcal{U}(a,b)$, where $a =$ \paramref{employee-timeout-min}{employee_timeout_min} and $b =$ \paramref{employee-timeout-max}{employee_timeout_max}. This staggers each employee's actions. When the employee returns from the timeout, if it does not have a current incident assigned to itself, it will have probability $P_{\text{create}} =$ \paramref{select-new-incident-chance}{select_new_incident_chance} to create a new incident and assign itself to it, or probability $P_{\text{pick}} =$ \paramref{select-unassigned-incident-chance}{select_unassigned_incident_chance} to pick an already existing incident from the priority queue of unassigned incidents. This has one notable exception: if there are any incidents marked as "high priority," the employee will always select the incident with the least amount of time left in its SLA. This forces incidents that need to be completed soon to always be the first off the queue. If the employee neither creates nor selects an incident, it returns to the beginning of the run loop and enters a timeout again. Figure \ref{fig:employee-flow} presents a simplified version of the state-transition diagram for an employee process.

Once an employee has an assigned incident, they enter another loop (the "work loop") that continues until one of the stop conditions is met. Those conditions are: the incident is handed back to the priority queue of unassigned incidents, the incident is reassigned, the incident is cancelled, or the incident is closed. At the beginning of the work loop, they immediately enter a "work session" on the incident. The length of this work session, in hours, is given by:
\begin{eqnarray}\label{eq:worksesslen}
T_{\text{work\_session}} = \text{min}(\mathcal{U}(a,b), \text{max}(T_{\text{SLA}} - T_{\text{elapsed}}, 0.05))
\end{eqnarray}
Where $a$ is the \paramref{employee-worksess-min}{employee_work_session_min} parameter, $b$ is the \paramref{employee-worksess-max}{employee_work_session_max} parameter, $T_{\text{SLA}}$ is the incident's service level agreement (in hours), and $T_{\text{elapsed}}$ is the time elapsed between the incident's creation and the current time in the simulation (in hours). At the end of each work session, the employee checks, in order, whether any of the following actions need to be performed: an access control burst, the correction of an incorrect field, a clarification, an incident reassignment, or an incident resolution, as shown in Figure \ref{fig:employee-flow}. 

An access control burst is when several access controls occur within a very short period of time, it represents a situation where an employee encounters an issue while handling an incident and must access it an unusually large number of times. A burst occurs with probability $P_{\text{access\_controls}} =$ \paramref{incident-blowup-chance}{incident_blowup_chance}, with the notable exception that a burst can not occur on an incident that has already had one. A burst is performed by randomly spacing out $X \sim \mathcal{U}\{15, 16, ..., 50\}$ access controls over $T = \text{max}(0, Z)$ hours, where $Z \sim \mathcal{N}(\mu = 2, \sigma = 0.33)$. We chose a range of 15 to 50 access controls during calibration to reproduce the magnitude of the access-control bursts observed in the authentic event logs, although in some rare cases these bursts can reach 100 or more access controls.

If any information submitted by the customer (such as their address or phone number) is incorrect or omitted, as determined by equation~\ref{eq:incorrectfield}, an employee has a 50\% chance during each work loop to detect the missing or incorrect field and attempt to fix it. We chose this probability during calibration to reproduce the frequency and progression of field corrections observed in the authentic event logs. When correcting a missing or incorrect field, a first clarification action is guaranteed to occur, with subsequent clarifications (which represent a back-and-forth with the customer) occurring with the probability given by:
\begin{eqnarray}\label{eq:retryclarification}
P_{\text{retry\_clarification}}(a ; r, d) = rd^a
\end{eqnarray}
Where $a$ is the number of previous attempts to clarify the field, $r$ is the \paramref{clarification-retry-chance}
{clarification_retry_chance} parameter and $d$ is the \paramref{clarification-retry-decay}{clarification_retry_decay} parameter. As with clarifying incorrect fields, an employee may instead send a ``standard'' clarification; this represents the employee reaching out to the customer for any reason other than an incorrect field, such as asking for additional information or updating them on the status of their incident. A standard clarification occurs with the probability given by:
\begin{eqnarray}\label{eq:clarifyprob}
P_{\text{clarification}}(p, f ; c) = \text{max}(0.4^p c f, 0.01)
\end{eqnarray}
Where $p$ is the number of previous clarifications on the incident, $f$ is the fraud indicator, equal to the \paramref{fraud-clarify-multiplier}{fraud_clarify_multiplier} parameter when the incident is marked as potential fraud and 1 otherwise, and $c$ is the \paramref{base-clarification-chance}{base_clarification_chance} parameter. Both an incorrect field clarification and a standard clarification function the same way. The employee enters a timeout representing the time they wait for the customer's response to their email or call. The length of this wait, in hours, is given by:
\begin{eqnarray}\label{eq:clarifylen}
T_{\text{clarification}} = \text{min}(\mathcal{U}(a,b), \text{max}(T_{\text{SLA}} - T_{\text{elapsed}}, 0.1))
\end{eqnarray}
Where $a$ is the \paramref{clarification-wait-min}{customer_clarification_wait_min} parameter, $b$ is the \paramref{clarification-wait-max}{customer_clarification_wait_max} parameter, $T_{\text{SLA}}$ is the incident's service level agreement (in hours), and $T_{\text{elapsed}}$ is the time elapsed between the incident's creation and the current time in the simulation (in hours).

A reassignment represents an employee concluding an incident early before it has been fully investigated. A reassignment will occur with probability $P_{\text{reassign}} =$ \paramref{base-reassign-chance}{base_reassign_chance}. In the event that an incident is reassigned, the employee will immediately exit the work loop and return to the start of the run loop. Every reassignment check is followed by a resolution check. A resolution represents the investigation into the incident reaching a proper conclusion, with a final decision made on the outcome and next steps. A resolution will occur with probability:
\begin{eqnarray}\label{eq:resolveprob}
P_{\text{resolve}}(s ; r) = \text{min}(0.2 + s r, 0.9)
\end{eqnarray}
Where $s$ is the number of completed work sessions on the incident, and $r$ is the \paramref{incident-resolution-sessions-weight}{incident_resolution_sessions_weight} parameter. If the incident is indeed determined to be ready to be resolved, then the employee will break out of the work loop early and start to close the incident, the process for which is defined in Section~\ref{sec:incidents}, specifically in Equations~\ref{eq:zresponse} and~\ref{eq:zsatisfaction}. At the end of the work loop, an employee can then take a work break. The length of this break, in hours, is given by:
\begin{eqnarray}\label{eq:workbreaklen}
T_{\text{work\_break}} = \mathcal{U}\left(0, \text{min}\left(\frac{1}{2}T_{\text{SLA}} - \frac{1}{2}T_{\text{elapsed}}, b\right)\right)
\end{eqnarray}
Where $b$ is the \paramref{employee-work-break-max}{employee_work_break_max} parameter, $T_{\text{SLA}}$ is the incident's service level agreement (in hours), and $T_{\text{elapsed}}$ is the time elapsed between the incident's creation and the current time in the simulation (in hours). When an employee returns from a work break, they must decide whether to continue working on the same incident or hand it off to the queue of unassigned incidents. This handoff occurs with probability:
\begin{eqnarray}\label{eq:handoffprob}
P_{\text{handoff}}(d ; h) = \text{min}\left(\frac{d}{8}, h\right)
\end{eqnarray}
Where $d$ is the length of the employee's break from working on the incident and $h$ is the \paramref{hand-over-chance}{hand_over_chance} parameter. After this handoff, the employee either returns to the start of the work loop and enters another work session on the same incident, or places the incident in the unassigned queue, returns to the start of the run loop, and enters another idle timeout.

\subsection{Incidents}\label{sec:incidents}
Incidents are the core object in the simulation; we store their journey at each step to produce the final output. When each incident is created by an employee, it is first assigned to one of three incident types: \textbf{claims}, \textbf{requests}, or \textbf{complaints} using a weighted random probability. Each incident is then also assigned a variant again using a weighted random probability and given a unique identifier known as the Incident ID. A variant represents a specific combination of the values in the category, subcategory, and description fields and the corresponding service level agreement that the incident starts with. Each incident type has its own unique list of the variants from which new incidents will be generated. The remaining incident fields are generated with a combination of different methods. Customer information such as name and address is generated entirely synthetically; other fields such as reception channel and provider are sampled from weighted distributions, and the remaining fields, such as transaction data, are chosen randomly from a uniform range. The incident type weights, variant weights, and distributions used to generate incident attributes are all defined in and editable through the YAML configuration file.

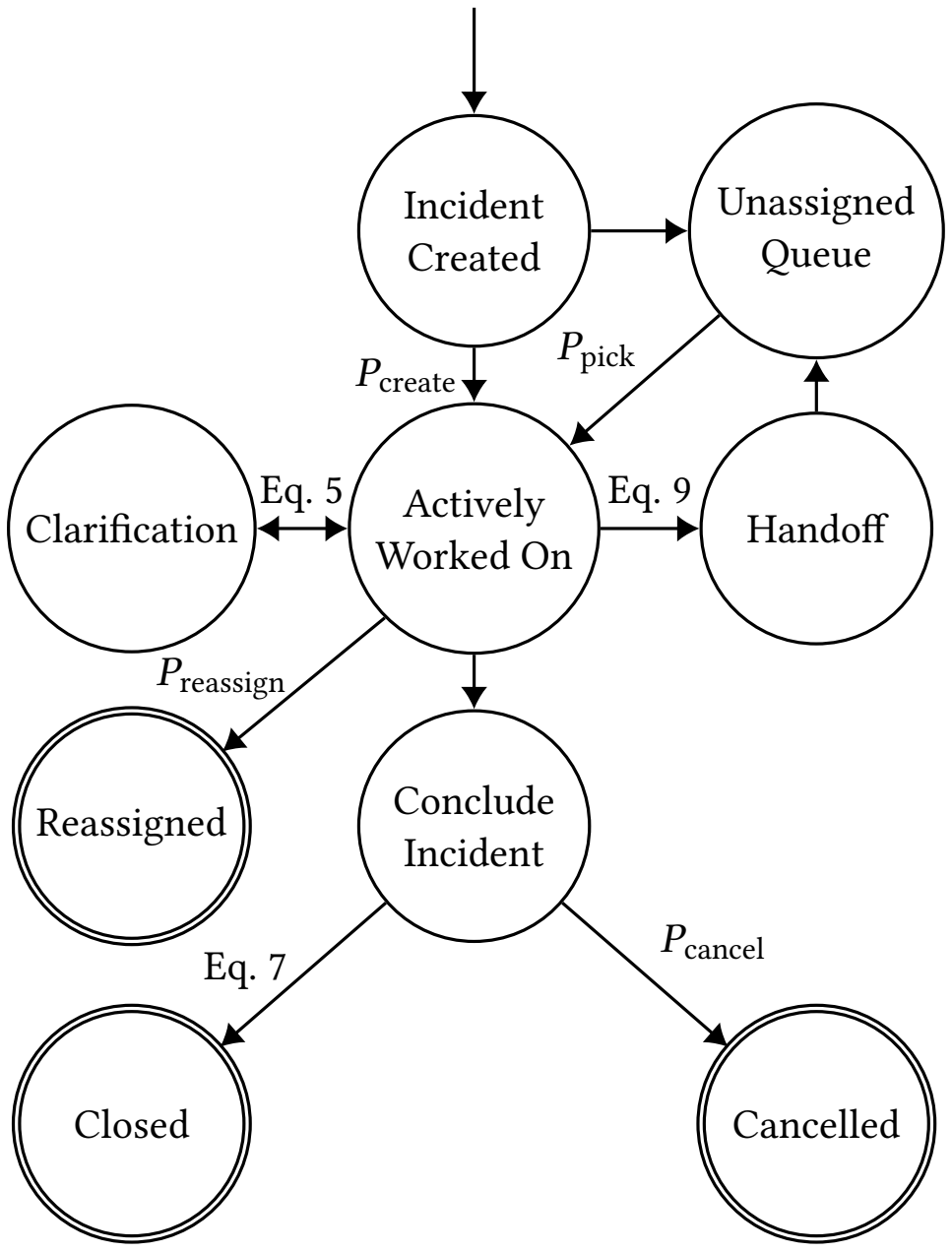
\begin{figure}[t]
\centering
\begin{tikzpicture}[
    scale=1,
    transform shape,
    line width=0.6pt,
    >={Latex[length=1.5mm, width=1.8mm]}
]
\small

\coordinate (start) at (0,1.5) {};
\node[draw, circle, align=center, minimum size=1.55cm](created) at (0,0) {Incident\\Created};
\node[draw, circle, align=center, minimum size=1.55cm](work) at (0,-2) {Actively\\Worked On};
\node[draw, circle, align=center, minimum size=1.55cm](queue) at (2.3,0) {Unassigned\\Queue};
\node[draw, circle, align=center, minimum size=1.55cm](clarify) at (-2.3,-2) {Clarification};
\node[draw, circle, align=center, minimum size=1.55cm](conclude) at (0,-4) {Conclude\\Incident};
\node[draw, double, circle, align=center, minimum size=1.55cm](reassigned) at (-2.3,-4) {Reassigned};
\node[draw, circle, align=center, minimum size=1.55cm](handoff) at (2.3,-2) {Handoff};
\node[draw, double, circle, align=center, minimum size=1.55cm](closed) at (-2.3,-6) {Closed};
\node[draw, double, circle, align=center, minimum size=1.55cm](cancelled) at (2.3,-6) {Cancelled};

\draw[->] (start) -- (created.north);
\draw[->] (created) -- node[left] {$P_{\text{create}}$} (work);
\draw[->] (created.east) -- (queue.west);
\draw[->] (queue) -- node[above left, inner sep=1pt, align=center] {$P_{\text{pick}}$} (work);
\draw[<->] (clarify.east) -- node[above, align=center] {Eq.~\ref{eq:clarifyprob}} (work.west);
\draw[->] (work.south) -- (conclude.north);
\draw[->] (work.east) -- node[midway, above] {Eq.~\ref{eq:handoffprob}} (handoff.west);
\draw[->] (work.south west) -- node[above left, yshift=-2mm] {$P_{\text{reassign}}$} (reassigned);
\draw[->] (handoff) -- (queue);
\draw[->] (conclude) -- node[above left, yshift=-2mm, align=center] {Eq.~\ref{eq:resolveprob}} (closed);
\draw[->] (conclude) -- node[above right] {$P_{\text{cancel}}$} (cancelled);

\end{tikzpicture}
\caption{Simplified state-transition diagram of an Incident}
\Description{}
\label{fig:incident-flow}
\end{figure}

During field population, certain fields may be generated to be missing or to contain incorrect information. These are referred to as "invalid" inputs. This captures both customer-side errors, such as the user entering the wrong address or phone number, and employee-side errors, such as the employee assigning the incident to the wrong transit. Only certain fields can receive invalid input, and each field has its own weight that assigns a probability for an invalid value in that field. These fields and their unique weights are stored in the \texttt{eligible\_invalid\_fields} list, and the probability of each supported field receiving an invalid input is given by:
\begin{eqnarray}\label{eq:incorrectfield}
P_{\text{invalid\_field}}(i; c) = c w_i
\end{eqnarray}
Where $i$ is the specific field, $w_i$ is the given weight for that field, and $c$ is the global \paramref{incorrect-field-chance}{incorrect_field_chance} parameter. Each occurrence of an incorrect or missing field is calculated independently, and therefore some incidents may begin with multiple invalid fields. The specific fields listed in \texttt{eligible\_invalid\_fields} and their weights are editable by the user through the YAML configuration file. Once an incident and its fields have been fully initialized, the incident will probabilistically either be worked on immediately by an employee or placed in the priority queue of unassigned incidents. From there, incidents will move between states of being worked on, being clarified, or being in the queue until they are either reassigned or concluded. Figure \ref{fig:incident-flow} presents a simplified version of the incident state-transition diagram of an incident.

The incident queue is used to store incidents that are not currently assigned to an employee. As described in section~\ref{sec:employees}, if, at the beginning of a work session, any high-priority incidents are unassigned, an employee must take from the queue instead of opening a new incident. An incident is considered high priority when the remaining time in its SLA falls below a specified proportion of its total SLA, as defined by:
\begin{eqnarray}\label{eq:priority}
T_{\text{SLA}} - T_{\text{elapsed}} \leq \theta T_{\text{SLA}}
\end{eqnarray}
Where $T_{\text{SLA}}$ is the incident's service level agreement (in hours), $T_{\text{elapsed}}$ is the time elapsed between the incident's creation and the current time in the simulation (in hours), and $\theta$ is the \paramref{incident-high-priority-threshold}{incident_high_priority_threshold} parameter. Eventually, as an incident moves through its life cycle, it will be ready to enter the resolution stage, as shown in Equation~\ref{eq:resolveprob}. In this stage, three important attributes representing the incident's final outcomes are determined and reported in the logs: the root cause, the response, and customer satisfaction.

The root cause attribute represents the underlying reason the employee's investigation deemed caused the incident. Potential root causes may include user error or a business-side mistake. Each incident has its own weighted distributions of the different potential root causes associated with that specific incident type. If the incident has the potential risks flag, the weight for that potential risk increases by one order of magnitude. The root cause is then sampled using the resulting weights. The specific root causes and their weights for each incident type is editable through the YAML configuration file. The response attribute represents whether the employee's final verdict on the incident, such as deciding to approve or deny some request, was favourable or non-favourable for the customer. Whether the simulated customer receives a favourable or non-favourable response to the incident is determined by the value of the incident's response score, which is given by:
\begin{eqnarray}\label{eq:zresponse}
Z_{\text{response}} = 0.4s^w + 0.4c^k + 0.2f
\end{eqnarray}
Where $s$ is the \paramref{session-factor-decay}{session_factor_decay} parameter, $w$ is the number of work sessions on the incident, $c$ is the \paramref{clarification-factor-decay}{clarification_factor_decay} parameter, $k$ is the number of clarifications on the incident, and $f$ is the risk factor indicator, equal to 0 when the root cause was deemed to be some risk factor and 1 otherwise. If a favourable response is not given, the response is deemed non-favourable, which naturally occurs with probability $1 - Z_{\text{response}}$. Similarly, the customer satisfaction attribute denotes whether the customer reported being satisfied or dissatisfied with the service they received and the outcome of their incident. The customer being satisfied occurs with a probability equal to the customer's satisfaction score. The customer is marked as dissatisfied otherwise. The value of the satisfaction score is given by:
\begin{eqnarray}\label{eq:zsatisfaction}
Z_{\text{satisfaction}} = 0.4 \text{max}\left(1 -\frac{T_{\text{elapsed}}}{T_{\text{SLA}}}, 0\right) + 0.6f
\end{eqnarray}
Where $T_{\text{SLA}}$ is the incident's service level agreement (in hours), $T_{\text{elapsed}}$ is the time elapsed between the incident's creation and the current time in the simulation (in hours), and $f$ is the favourable response indicator, equal to 1 when the incident is given a favourable response and 0 otherwise. Once these final outcome attributes are determined, the incident is closed, and its life cycle is complete.


We evaluate the simulation by comparing the structural characteristics of the synthetic event log data with the authentic event log data. Variant analysis examines the distribution of the different unique incident activity sequences. We specifically focus on the ten most common variants, where a variant is a distinct ordered sequence of activities. The top ten variants were chosen as a natural cutoff to assess the most common activity sequences in both data sets. Path analysis then examines the ``path'' taken in each variant through its life cycle, including which specific events are present, their ordering, and the incident outcome. These two approaches will assess how closely the simulation reproduces observed patterns in the original process, and identify discrepancies that require further parameter calibration.

\subsection{Variant Analysis}
Table~\ref{tab:variant_comparison} presents the ten most frequent variants in each data set and the proportion of cases that belong to them. Variants are ranked independently, so the same ranking in the table does not mean the two variants represent the exact same sequence of activities; instead, this analysis focuses on the distribution and concentration of different variants across all incidents.
\begin{table}[ht]
    \centering
    \caption{Variants in the authentic and synthetic event logs}
    \label{tab:variant_comparison}
    \begin{tabular*}{\columnwidth}{
        @{\extracolsep{\fill}}lrrrr@{}
    }
        \toprule
        & \multicolumn{2}{c}{\textbf{Authentic}}
        & \multicolumn{2}{c}{\textbf{Synthetic}} \\
        \cmidrule(lr){2-3} \cmidrule(lr){4-5}

        \textit{Variant}
        & \textit{Count} & \textit{Coverage}
        & \textit{Count} & \textit{Coverage} \\
        \midrule

        \#1  & 9.6K  & 38\% & 209 & 6\% \\
        \#2  & 6.08K & 24\% & 206 & 6\% \\
        \#3  & 2.19K & 9\%  & 125 & 4\% \\
        \#4  & 947   & 4\%  & 114 & 3\% \\
        \#5  & 795   & 3\%  & 97  & 3\% \\
        \#6  & 777   & 3\%  & 85  & 2\% \\
        \#7  & 740   & 3\%  & 67  & 2\% \\
        \#8  & 659   & 3\%  & 57  & 2\% \\
        \#9  & 600   & 2\%  & 40  & 1\% \\
        \#10 & 425   & 2\%  & 39  & 1\% \\
        \bottomrule
    \end{tabular*}

    \smallskip
    \parbox{\columnwidth}{
        \centering
        \textit{Authentic:} 10 of 193 variants; 22.8K of 25.2K cases covered (91\%)\par
        \textit{Synthetic:} 10 of 819 variants; 1.04K of 3.49K cases covered (30\%)\par
    }
\end{table}
The authentic event logs contain 193 different variants across approximately 25,000 cases, where the top ten account for over 90\% of all cases. The top two most frequent variants alone account for over 60\% of cases, indicating that much of the real system is focused on a small number of reoccurring sequences. In contrast, the synthetic event logs contain 819 variants across approximately 3,500 cases. This larger variant count was a deliberate choice as to capture more edge cases and outliers in the simulated data. The top ten synthetic variants account for only 30\% of cases and the two most frequent variants account for just 12\% of cases. From this we can see that the distribution of authentic variants is very uneven, with two dominate variants accounting for most cases and a long tail of much more infrequent variants, while the synthetic variants are more evenly distributed with cases that are clearly dominant but by a much lesser extent than seen in the authentic data. The comparatively minimal number of event logs in the synthetic data is a result of the \paramref{sim-length}{simulation_length} and \paramref{employee-count}{employee_count} parameters. Their initial values were chosen to balance a desire for an expansive data set and a desire for a reasonable simulation runtime. Increasing either parameter would directly correspond to an increase in the synthetic event log size, although at the cost of increased compute time. Whereas the difference in variant distribution occurs because of the deep rooted probabilistic nature of the simulation itself. The stochastic behaviour present in the simulation generates a much wider range of possible action sequences than in the authentic data. Here we can see that our attempt to capture all possible edge cases and rare behaviours overachieved its goal and went so far as to cause the variants to exhibit a more uniform coverage.

\subsection{Path Analysis}\label{sec:pathanal}
Figure~\ref{fig:path_comparison} shows the activity paths for the ten most frequent variants in the authentic and synthetic event logs, respectively. We can see several common activities between the two: start status updates, pending status updates, closed status updates, incident type recording, response type recording, and access controls. Within the selected variants, access controls occur 2.26 times per case in the authentic data, and 2.38 times per case in the synthetic data. This suggests the simulation produces a similar average frequency of this activity. We also see that the ratio of favourable to non-favourable incident responses is extremely similar between data sets, with the authentic variants assigning a favourable response about 84\% of the time and the synthetic variants assigning a favourable response about 86\% of the time. This is notable because it indicates that the simulation approximates the favourable-response proportion well.
\begin{figure*}[t]
    \centering

    \begin{minipage}[t]{0.48\textwidth}
        \vspace{0pt}
        \centering
        \begin{tikzpicture}[x=1cm, y=0.7cm,
  event/.style={circle,draw=teal!75!black,fill=white,
    line width=1.2pt,minimum size=0.23cm,inner sep=0pt},
  activity/.style={draw=black!35,rounded corners=2pt,fill=white,
    anchor=west,align=left,
    inner xsep=1pt,inner ysep=2.5pt,text width=2.1cm},
  primary/.style={->,draw=teal!75!black,line width=1.2pt},
  secondary/.style={->,draw=teal!75!black,line width=0.65pt},
  count/.style={fill=white,inner sep=1pt,text=teal!55!black,
    font=\footnotesize}]

  \node[event] (start) at (0,0) {};
  \node[anchor=west,font=\bfseries] at (0.25,0.05) {Start};
  \node[anchor=west,font=\footnotesize] at (0.25,-0.4)
    {22.8K cases};

  \node[event] (access) at (0,-2.15) {};
  \node[activity] at (0.25,-2.15)
    {Access control\\[-3pt]{\footnotesize 51.6K times}};

  \node[event] (closed) at (0,-4.35) {};
  \node[activity] at (0.25,-4.35)
    {Closed\\[-3pt]{\footnotesize 22.8K times}};

  \node[event] (requests) at (0,-6.65) {};
  \node[activity] at (0.25,-6.65)
    {INCIDENT TYPE Requests\\[-3pt]{\footnotesize 19.5K times}};

  \node[event] (claims) at (2.75,-6.65) {};
  \node[activity] at (3.0,-6.65)
    {INCIDENT TYPE Claims\\[-3pt]{\footnotesize 3.35K times}};

  \node[event] (pending) at (0,-9.1) {};
  \node[activity] at (0.25,-9.1)
    {Pending\\[-3pt]{\footnotesize 22.8K times}};

  \node[event] (nonfav) at (-3.15,-11.8) {};
  \node[activity] at (-2.9,-11.8)
    {RESPONSE TYPE Non-Favorable\\[-3pt]
     {\footnotesize 2.14K times}};

  \node[event] (fav) at (0,-11.8) {};
  \node[activity] at (0.25,-11.8)
    {RESPONSE TYPE Favorable\\[-3pt]
     {\footnotesize 19.2K times}};

  \node[event,fill=teal!75!black] (finish) at (0,-14.25) {};

  \draw[primary] (start) -- (access);
  \node[count] at (-0.45,-1) {21.9K};

  \draw[secondary,rounded corners=5pt]
    (access.south) -- (0,-2.75)
    -- (-0.75,-2.75)
    -- (-0.75,-1.55)
    -- (0,-1.55)
    -- (access.north);
  \node[count] at (-0.75,-2.15) {10.3K};

  \draw[primary] (access) -- (closed);
  \node[count] at (-0.45,-3.27) {21.9K};

  \draw[secondary,rounded corners=5pt]
    (0.05,-0.9) -- (2.7,-0.9)
    -- (2.7,-3.25) -- (0.05,-3.25);
  \node[count] at (2.7,-2.15) {947};

  \draw[primary] (closed) -- (requests);
  \node[count] at (-0.45,-5.47) {19.5K};

  \draw[secondary,rounded corners=5pt]
    (0.05,-5.35) -- (2.75,-5.35) -- (claims);
  \node[count] at (1.55,-5.35) {3.35K};

  \draw[primary] (requests) -- (pending);
  \node[count] at (-0.45,-7.86) {19.5K};

  \draw[secondary,rounded corners=5pt]
    (claims) -- (2.75,-8.05) -- (0.05,-8.05);
  \node[count] at (1.55,-8.05) {3.35K};

  \draw[primary] (pending) -- (fav);
  \node[count] at (-0.45,-10) {19.2K};

  \draw[secondary,rounded corners=5pt]
    (-0.05,-10.25) -- (-3.15,-10.25) -- (nonfav);
  \node[count] at (-1.55,-10.25) {2.14K};

  \draw[primary] (fav) -- (finish);

  \draw[secondary,rounded corners=5pt]
    (nonfav) -- (-3.15,-13.4) -- (-0.05,-13.4);

\end{tikzpicture}
        \par\smallskip
        \textbf{(a) Authentic event logs}
    \end{minipage}
    \hfill
    \begin{minipage}[t]{0.48\textwidth}
        \vspace{0pt}
        \centering
        \begin{tikzpicture}[x=1cm, y=0.7cm,
  event/.style={circle,draw=teal!75!black,fill=white,
    line width=1.2pt,minimum size=0.23cm,inner sep=0pt},
  activity/.style={draw=black!35,rounded corners=2pt,fill=white,
    anchor=west,align=left,
    inner xsep=1pt,inner ysep=2.5pt,text width=2.1cm},
  primary/.style={->,draw=teal!75!black,line width=1.2pt},
  secondary/.style={->,draw=teal!75!black,line width=0.65pt},
  count/.style={fill=white,inner sep=1pt,text=teal!55!black,
    font=\footnotesize}]

  \node[event] (start) at (0,0) {};
  \node[anchor=west,font=\bfseries] at (0.25,0.05) {Start};
  \node[anchor=west,font=\footnotesize] at (0.25,-0.4)
    {1.04K cases};

  \node[event] (pending) at (0,-1.85) {};
  \node[activity] at (0.25,-1.85)
    {Pending\\[-3pt]{\footnotesize 1.04K times}};

  \node[event] (requests) at (0,-4.15) {};
  \node[activity] at (0.25,-4.15)
    {INCIDENT TYPE Requests\\[-3pt]{\footnotesize 1.04K times}};

  \node[event] (access) at (0,-7.6) {};
  \node[activity] at (0.25,-7.6)
    {Access control\\[-3pt]{\footnotesize 2.48K times}};

  \node[event] (clarification) at (-4.10,-7.6) {};
  \node[activity,text width=2.4cm] at (-3.85,-7.5)
    {CLARIFICATION Missing\\Information\\[-3pt]
     {\footnotesize 79 times}};

  \node[event] (closed) at (0,-10.55) {};
  \node[activity] at (0.25,-10.55)
    {Closed\\[-3pt]{\footnotesize 1.04K times}};

  \node[event] (nonfav) at (-3.15,-13.0) {};
  \node[activity] at (-2.9,-13.0)
    {RESPONSE TYPE\\Unfavorable\\[-3pt]
     {\footnotesize 142 times}};

  \node[event] (fav) at (0,-13.0) {};
  \node[activity] at (0.25,-13.0)
    {RESPONSE TYPE Favorable\\[-3pt]
     {\footnotesize 897 times}};

  \node[event,fill=teal!75!black] (finish) at (0,-15.45) {};

  \draw[primary] (start) -- (pending);
  \node[count] at (-0.45,-0.85) {526};

  \draw[primary] (pending) -- (requests);
  \node[count,anchor=west] at (0.12,-3.0) {526};

  \draw[primary] (requests) -- (access);
  \node[count] at (-0.3,-5.2) {459};

  \draw[primary] (access) -- (closed);
  \node[count] at (-0.45,-8.75) {875};

  \draw[secondary,rounded corners=5pt]
    (0.05,-0.75) -- (2.70,-0.75) --
    (2.70,-2.65) -- (0.05,-2.65);
  \node[count] at (2.70,-2.10) {513};

  \draw[secondary,rounded corners=5pt,
    preaction={draw=white,line width=2.8pt,-}]
    (0.05,-5.25) -- (3.10,-5.25) --
    (3.10,-0.95) -- (0.05,-0.95);
  \node[count] at (3.10,-3.90) {513};

  \draw[primary,rounded corners=5pt]
    (-0.05,-2.55) -- (-1.10,-2.55) --
    (-1.10,-6.50) -- (-0.05,-6.50);
  \node[count] at (-1.10,-4.60) {416};

  \coordinate (bypassjoin) at (2.40,-9.50);

  \draw[secondary,-,rounded corners=5pt,
    preaction={draw=white,line width=2.8pt,-}]
    (-0.05,-2.80) -- (-0.60,-2.80) --
    (-0.60,-5.60) -- (2.70,-5.60) --
    (2.70,-9.50) -- (bypassjoin);
  \node[count] at (2.70,-7.40) {97};

  \draw[secondary,-,rounded corners=5pt,
    preaction={draw=white,line width=2.8pt,-}]
    (0.05,-5.40) -- (3.10,-5.40) --
    (3.10,-9.50) -- (bypassjoin);
  \node[count] at (3.10,-7.4) {67};

  \draw[secondary] (bypassjoin) -- (0.05,-9.50);

  \draw[primary,rounded corners=5pt]
    (access.south) -- (0,-8.20)
    -- (-0.75,-8.20)
    -- (-0.75,-7.00)
    -- (0,-7.00)
    -- (access.north);
  \node[count] at (-0.75,-7.60) {626};

  \draw[secondary,rounded corners=5pt]
    (-0.05,-9.05) -- (-4.10,-9.05) --
    (clarification.south);
  \node[count] at (-2.05,-9.05) {79};

  \draw[secondary,rounded corners=5pt,
    preaction={draw=white,line width=2.8pt,-}]
    (clarification.north) -- (-4.10,-5.95) --
    (-0.05,-5.95);
  \node[count] at (-2.65,-5.95) {79};

  \draw[primary] (closed) -- (fav);
  \node[count] at (-0.45,-11) {897};

  \draw[secondary,rounded corners=5pt]
    (-0.05,-11.35) -- (-3.15,-11.35) -- (nonfav);
  \node[count] at (-1.55,-11.35) {142};

  \draw[primary] (fav) -- (finish);
  \node[count] at (-0.45,-14.15) {897};

  \draw[secondary,rounded corners=5pt]
    (nonfav) -- (-3.15,-14.60) -- (-0.05,-14.60);
  \node[count] at (-1.55,-14.60) {142};

\end{tikzpicture}
        \par\smallskip
        \textbf{(b) Synthetic event logs}
    \end{minipage}

    \caption{Activity paths associated with the ten most frequent
    variants in (a) the authentic and (b) the synthetic event logs.}
    \Description{Side-by-side activity-path diagrams comparing
    the ten most frequent variants in the authentic and synthetic
    event logs.}
    \label{fig:path_comparison}
\end{figure*}
In contrast, the most noticeable difference is the order of the authentic activity sequence and the added complexity of the synthetic activity sequence. The authentic data contains ``Closed'' at the beginning of the sequence and ``Pending'' at the end, indicating some inconsistency in the customer support system's logging, as these events should appear at the end and the beginning of the sequence respectively. We also see that the synthetic logs contain much more complex and elaborate paths. This relates to the more even spread of synthetic variants in Table~\ref{tab:variant_comparison}, as the simulation creates not just more variant types but, on average, more complex variants. The top ten authentic variants capture 91\% of cases yet show much simpler behaviour than the synthetic equivalent. The clearest example is the ``Clarification'' event, which does not appear in any of the ten most frequent authentic variants but does appear in the top ten synthetic variants. The distribution of incident types also differs. Authentic data contains both requests and claims, with a strong bias toward requests, whereas the ten most frequent synthetic variants contain only requests. Complaints are therefore absent from the ten most frequent variants of either data set. Tuning the clarification- and incident-type-related parameters would address both issues.

Overall, the variant and path analysis show that the simulation reproduces several common activities and broadly similar access control and response-type proportions, but differences exist in variant distribution and complexity, activity ordering, clarification behaviour, and incident-type occurrence. These findings will motivate future work.


\section{Related Work}\label{sec:related}
The use of business process simulation to create synthetic event logs is well established. Riess reviewed prevailing open-source business process simulation frameworks and assessed their ability to generate synthetic data~\cite{Riess24}. This review led him to create SynBPS, a parametric simulation framework for generating event log data in Python. SynBPS aimed to fill a gap in the research by building a framework that emphasizes theoretical processes that can be varied through parameters for hypothesis testing related to the data-generating process. SynBPS provides control over process complexity, trace duration, trace distributions, and case arrivals, enabling experiments in predictive process monitoring. His work is unique because it is not designed to be integrated into an existing process or information system. The parameters he exposes to the user differ greatly from our own. The parameters in our work focus on low-level employee behaviour and incident outcomes for a specific business system, whereas his parameters control high-level changes that can create drastically different systems between simulation runs. Fairooz et al. proposed a simulation-based framework that allows semi-structured processes that produce sparse event logs to still benefit from process mining even where timestamp data is limited or incomplete~\cite{Fairooz25}. Their approach augments existing event logs with additional synthetic event logs to enable process mining for process enhancement. They demonstrate this framework by applying it to the assessment extension request process in a higher education institution, building a simulation with Simul8 that, like our work, uses discrete-event simulation and is controlled through several parameters. Like ours, this approach first performs exploratory analysis on the limited but available authentic data to build a baseline understanding from which the process model can be built, and parameter values can be chosen. However, their approach compensates for gaps in the original data arising from limited recording of the underlying system itself, while our work focuses on creating entirely new event logs informed by authentic data that is fully complete but whose use is constrained by data privacy restrictions. 

Before building the simulation, we create a business process model for the system we are simulating. Martin et al. provided a structured basis for how process mining can support business process model construction~\cite{Martin16}. They identify the core modelling tasks as determining (1) the entities and their types, attributes, and arrival rates; (2) the activities and their durations and queue behaviour; (3) the control flow; and (4) the resource requirements and scheduling. They highlight the limitations in extracting these attributes directly from event logs and emphasize the need for information beyond just the event traces. Camargo et al. expanded on established methods for automated process discovery that use process mining to extract business process simulation models from system event logs~\cite{Camargo20}. The previous work left the task of further fine-tuning the model for additional accuracy to the user to do manually. Their contribution was an automated method for extracting the business process model and then performing hyperparameter optimization to maximize the resulting model's accuracy. Our methodology did not involve fully automated log-based process discovery; rather, our model (in relation to the emphasis made by Martin et al \cite{Martin16}.) was produced with a combination of initial process discovery and then significant additional input from system experts and key stakeholders.

\section{Conclusion}\label{sec:conclusion}
In this work, we presented a configurable discrete-event business process simulation to generate synthetic event logs for a financial institution's customer support system. A sample of authentic event logs and input from system experts was used to design the underlying process model and to create the probabilistic behaviour that controls employee actions and incident outcomes. The simulation represents the system through individual employees' actions and the progression of incidents through their life cycle, as employees continuously select or create incidents, enter work sessions, perform clarifications, and take work breaks before handing off or concluding their work. The simulation makes its behavioural assumptions explicit through parameterization. These parameters provide key functionality, such as the ability to fine-tune the model, test hypotheses, or vary the size of the synthetic data it produces, giving the user significant control over the simulation's inner workings. By generating event logs synthetically, the simulation produces versions of the alternative event logs that are free of private customer personal or financial data and therefore can be processed and mined to extract insights representative of the original system. Validation of the simulation model and generated event logs by subject matter experts from our industry partner strengthened the practical contribution of this work, while comparison with authentic event logs further showed that the simulation reproduces several important process characteristics. This validates our approach for generating synthetic event-logs in cases where authentic data is limited.

Future work will first focus on improving simulation calibration. Automated parameter calibration, as seen in work by Camargo et al. \cite{Camargo20}, has large potential to increase the accuracy of our simulation model without the need to perform additional manual fine-tuning. If additional performance gains are still required, the system will be extended to include more complex functionality, such as modelling incident arrival rates, dynamic staffing levels, employee specializations and roles, more detailed employee work sessions, and employee task-level probabilistic behaviour. We will also explore the specific level of disclosure of sensitive process information present in the event logs and will specifically investigate event log sanitization techniques, such as those discussed by Fahrenkrog-Petersen et al~\cite{Fahrenkrog23}. This will be done to determine how much proprietary information about the institution's customer service system can be reconstructed through the synthetic event logs, because while additional accuracy is beneficial to our goals, it also comes with the privacy risk that additional information about the underlying system itself may be revealed. 



\begin{acks}
Special thanks to José Lara from Scotiabank International Banking for their help and support throughout this project.
\end{acks}



\bibliographystyle{ACM-Reference-Format} 
\bibliography{references}

@misc{simpy26,
  author        = {{SimPy}},
  month         = may,
  day           = "26",
  year          = "2026",
  title         = "SimPy Overview",
  howpublished  = "Website",
  url           = "https://simpy.readthedocs.io/en/4.1.2/",
  lastaccessed  = "August 19, 2026"
}

@article{DeWeerdt13,
  title = {Process Mining for the multi-faceted analysis of business processes—A case study in a financial services organization},
  author = {De Weerdt, J. and Schupp, A. and Vanderloock, A. and Baesens, B.},
  journal = {Computers in Industry},
  volume = {64},
  number = {1},
  pages = {57--67},
  year = {2013},
  doi = {10.1016/j.compind.2012.09.010}
}

@article{Aydemir9,
  title = {A Hybrid Process Mining Approach for Business Processes in Financial Organizations},
  author = {Aydemir, F. and Pabuccu, Y. and Basciftci, F.},
  journal = {Procedia Computer Science},
  volume = {158},
  pages = {244--253},
  year = {2019},
  doi = {10.1016/j.procs.2019.09.048}
}

@inproceedings{Fairooz25,
  author = {Fairooz, T. and Iftikhar, A. and Tariq, Z. and McClean, S. and McChesney, I.},
  booktitle = {2025 12th International Conference on Information Technology (ICIT)}, 
  title = {Enhancing Process Mining on Sparse Event Logs: A Simulation-Driven Academic Case Study}, 
  year = {2025},
  pages = {671--676},
  publisher = {IEEE},
  address = {Amman, Jordan},
  doi = {10.1109/ICIT64950.2025.11049219}
}

@inproceedings{Assefa20,
  author = {Assefa, S. and Dervovic, D. and Mahfouz, M. and Tillman, R. and Reddy, P. and Veloso, M.},
  booktitle = {Proceedings of the First ACM International Conference on AI in Finance},
  title = {Generating synthetic data in finance: opportunities, challenges and pitfalls},
  year = {2021},
  articleno = {44},
  numpages = {8},
  publisher = {Association for Computing Machinery},
  address = {New York, NY, USA},
  doi = {10.1145/3383455.3422554}
}

@article{Martin16,
  author = {Martin, N. and Depaire, B. and Caris, A.},
  title = {The Use of Process Mining in Business Process Simulation Model Construction},
  journal = {Business \& Information Systems Engineering},
  volume = {58},
  number = {1},
  pages = {73--87},
  year = {2016},
  doi = {10.1007/s12599-015-0410-4}
}

@article{Camargo20,
  author = {Camargo, M. and Dumas, M. and Gonz{\'a}lez-Rojas, O.},
  title = {Automated Discovery of Business Process Simulation Models from Event Logs},
  journal = {Decision Support Systems},
  volume = {134},
  pages = {113284},
  year = {2020},
  doi = {10.1016/j.dss.2020.113284}
}

@article{Fahrenkrog23,
  author = {Fahrenkrog-Petersen, S. and van der Aa, H. and Weidlich, M.},
  title = {Optimal Event Log Sanitization for Privacy-Preserving Process Mining},
  journal = {Data \& Knowledge Engineering},
  volume = {145},
  pages = {102175},
  year = {2023},
  doi = {10.1016/j.datak.2023.102175}
}

@article{Riess24,
  author = {Riess, M.},
  title = {SynBPS: a parametric simulation framework for the generation of event-log data},
  journal = {SIMULATION},
  volume = {100},
  number = {8},
  pages = {849--870},
  year = {2024},
  doi = {10.1177/00375497241233326},
}

@book{Aalst16,
  author = {van der Aalst, W.},
  title = {Process Mining: Data Science in Action},
  publisher = {Springer Berlin Heidelberg},
  address = {Berlin, Heidelberg},
  edition = {2nd},
  year = {2016},
  doi = {10.1007/978-3-662-49851-4}
}

@InProceedings{Aalst10,
  author = {van der Aalst, W.},
  booktitle = {"Enterprise and Organizational Modeling and Simulation"},
  title = {Business Process Simulation Revisited},
  year = {2010},
  publisher = {Springer Berlin Heidelberg},
  address = {Berlin, Heidelberg},
  pages = {1--14},
  doi = {10.1007/978-3-642-15723-3_1}
}

@inproceedings{Banks99,
  author = {Banks, Jerry},
  title = {Introduction to simulation},
  year = {1999},
  publisher = {Association for Computing Machinery},
  address = {New York, NY, USA},
  doi = {10.1145/324138.324142},
  booktitle = {Proceedings of the 31st Conference on Winter Simulation: Simulation---a Bridge to the Future - Volume 1},
  pages = {7–13}
}


\end{document}